\documentclass[manuscript,acmsmall,nonacm]{acmart}

\AtBeginDocument{%
  }

\usepackage{subcaption}

\setcopyright{none}
\begin{document}

%% ========================================
%%  Title and Author Information
%% ========================================
\title[Trolling, Social Comparison, and the Anatomy of Digital Hostility on Chinese Social Media]{``Some Peers Simply Cannot Stand Seeing Others Do Well'': Trolling, Social Comparison, and the Anatomy of Digital Hostility on Chinese Social Media}

\author{Haiqi Shen}
\email{hs7619206@gmail.com}
\affiliation{%
  \institution{University of Texas at San Antonio}
  \city{San Antonio}
  \state{Texas}
  \country{USA}
}

\author{Wensi Jiang}
\email{wensi.jiang@unsw.edu.au}
\affiliation{%
  \institution{UNSW Canberra}
  \city{Canberra}
  \state{ACT}
  \country{Australia}
}

\author{Zexuan Liu}
\email{zexuanl@illinois.edu}
\affiliation{%
  \institution{University of Illinois Urbana-Champaign}
  \city{Urbana}
  \state{Illinois}
  \country{USA}
}

\author{Mengyi Wei}
\email{mengyi.wei@tum.de}
\affiliation{%
  \institution{Technical University of Munich}
  \city{Munich}
  \country{Germany}
}

\author{Yaoyao Qian}
\email{qian.ya@northeastern.edu}
\affiliation{%
  \institution{Northeastern University}
  \city{Boston}
  \state{Massachusetts}
  \country{USA}
}

\author{Gordon Tsai}
\email{tsaiwaiyamgordon1126@gmail.com}
\affiliation{%
  \institution{Independent Researcher}
  \city{San Jose}
  \state{California}
  \country{USA}
}

\author{Manika Lamba}
\email{manika@ou.edu}
\affiliation{%
  \institution{University of Oklahoma}
  \city{Norman}
  \state{Oklahoma}
  \country{USA}
}

\author{Kyrie Zhou}
\email{kyrie.zhou@utsa.edu}
\affiliation{%
  \institution{University of Texas at San Antonio}
  \city{San Antonio}
  \state{Texas}
  \country{USA}
}

\renewcommand{\shortauthors}{Shen et al.}

%% ========================================
%%  Abstract
%% ========================================
\begin{abstract}
This study examines how trolling operates as a communicative practice on Chinese social media, using 60,823 comments collected from Xiaohongshu.
We combine prompt-engineered classification with large language models and qualitative thematic coding to ask what trolling attacks, why it is mounted, and how it is phrased.
The analysis identifies 1,466 trolling comments and develops a topic-motivation-strategy (TMS) taxonomy with fourteen targets, ten motivations, and seven rhetorical strategies.
Across the corpus, hostility toward visible achievement takes a consistent form that we call status deflation, in which a shared accomplishment is publicly reduced to something unearned, exaggerated, or unworthy of notice.
Because target labels can be assigned at corpus scale, we describe how the fourteen targets distribute across the classified comments; motivations and strategies are analyzed qualitatively on a reliability-checked sample of 147 dual-coded instances.
Trolling in this setting is therefore better read as patterned social conduct than as random disruption, and the taxonomy indicates which behavioral signals moderation would need to read together.
\end{abstract}

%% ========================================
%%  CCS Concepts and Keywords
%% ========================================



%% ========================================
%%  Submission / Acceptance Dates
%% ========================================
%% Review submission: volume / number / article number / DOI and the \received
%% history are generated by ACM TAPS at production, so the sample dates go away.
% \received{XX February 20XX}
% \received[revised]{XX March 20XX}
% \received[accepted]{XX June 20XX}

\maketitle

%% ---------------------------------------------------------------------------
%% Structure map for PACM HCI/CSCW (CSCW 2027), Mixed Methods track:
%%   Introduction (gap -> RQs -> contributions) | Related Work | Method
%%   (definition, corpus, annotation, LLM pipeline, thematic coding) | Results |
%%   Discussion (interpretation, cultural specificity, implications) |
%%   Limitations and Future Work (own section) | Conclusion | References
%% No prose was rewritten in this pass.
%% ---------------------------------------------------------------------------
\section{Introduction}\label{sec1}
The rapid platformization of everyday life has fundamentally reshaped public discourse, creating new spaces for connection and expression alongside persistent and evolving forms of antisocial behavior. Among these, online trolling, defined as deliberate, provocative communication intended to disrupt constructive dialogue or elicit emotional reactions, has emerged as a significant challenge for platform governance, community health, and user well-being \cite{Ref1}. Far from isolated acts of mischief, contemporary trolling operates as a systematic practice that erodes communal trust, polarizes public deliberation, and undermines the quality of online discourse across diverse cultural and linguistic ecosystems \cite{Ref23,Ref35}.

While substantial scholarship has examined trolling in Western, predominantly anonymous online environments \cite{Ref52}, the phenomenon remains poorly understood within the unique socio-technical landscape of Chinese social media. Platforms such as Xiaohongshu, a lifestyle-sharing platform with over 300 million monthly active users, have cultivated a culture centered on curated displays of personal achievement, travel, consumption, and aesthetic taste. Such content inherently triggers upward social comparison and status anxiety \cite{Ref3}, as users encounter curated highlights of elite academic credentials, prestigious careers, and selective lifestyle markers. Unlike the diffuse, generalized antagonism observed in early internet forums, trolling on these platforms often functions as a targeted form of social critique, weaponized against specific symbols of elite achievement and institutional privilege. This strategic targeting is deeply embedded in the prevailing cultural currents of Involution (Neijuan) and Lying Flat (Tangping) among Chinese youth \cite{Ref65,Ref66}, which frame individual success as increasingly unattainable and structurally illegitimate.

The linguistic complexity of Chinese further compounds these challenges. Chinese social media discourse relies heavily on sarcasm, irony, and culturally specific metaphors, rhetorical strategies that systematically evade keyword-based filtering and polarity-based detection \cite{Ref19,Ref49,Ref68}. The pragmatic ambiguity of these expressions, in which ostensibly positive language is deployed for derision, creates a fundamental obstacle for automated moderation systems attempting to distinguish hostile aggression from legitimate critical commentary at scale. Addressing this challenge demands an analytical approach that integrates the interpretive depth of qualitative coding with the computational power of large language models (LLMs) for context-aware semantic analysis \cite{Ref25,Ref12,Ref6}. Recent work has demonstrated that LLM-based approaches can effectively capture such subtle linguistic cues, outperforming traditional classifiers in nuanced content moderation tasks \cite{Ref57}.

This gap is consequential for both theory and practice. On the theoretical side, existing accounts of trolling are largely built from English-language, forum- and Twitter-based datasets, and their constructs, such as anonymity-driven disinhibition, generalized mischief, and identity-based harassment, do not straightforwardly transfer to a visual lifestyle platform where users share real, often identifiable achievements \cite{Ref60,Ref61,Ref62}. On the practical side, Chinese platforms are among the largest content-moderation environments in the world, yet few studies connect the observable toxicity in user comments to the cultural meanings that make it intelligible \cite{Ref52,Ref68}. Understanding whether trolling on such platforms is random deviance or patterned social commentary is therefore not merely an academic exercise: it determines whether moderation should be deployed uniformly or calibrated to the specific topics, motives, and rhetorical forms that actually drive hostile engagement.

To address these gaps, this study treats trolling as a behavior to be characterized rather than as a prevalence phenomenon to be estimated. We analyze 60,823 comments collected from Xiaohongshu, use DeepSeek-V2 \cite{Ref6} to classify trolling at corpus scale, and complement that classification with a topic-motivation-strategy (TMS) taxonomy of the targets, motivations, and rhetorical strategies that trolling comments enact. Two research questions guide the analysis:

\begin{itemize}
    \item RQ1: What do trolling comments attack, and how are those targets distributed across the sampled discourse?
    \item RQ2: Which motivations and rhetorical strategies organize trolling as a communicative practice?
\end{itemize}

The pipeline identifies 1,466 trolling comments in the 60,823-comment corpus, with a trolling-class precision of 0.90, recall of 0.86, and F1 of 0.88 for the prompt-engineered DeepSeek-V2 classifier.
Inductive coding of these comments yields a topic-motivation-strategy (TMS) taxonomy with fourteen targets, ten motivations, and seven rhetorical strategies.
Read together, the three dimensions show that hostility is organized rather than incidental: commenters select targets that a post makes visible, impute a motive, and phrase the attack through a small set of rhetorical forms.
Because target labels can be assigned at corpus scale, we also describe how the fourteen targets distribute across the 1,466 comments, and we treat that distribution as a description of the sampled corpus rather than as an estimate of platform-wide prevalence.

This work contributes to CSCW and social computing research in four ways. First, it characterizes trolling as a structured communicative practice and supplies a TMS taxonomy that separates what is attacked, why the attack is mounted, and how it is phrased, so that later work can code the same dimensions in other linguistic settings. Second, it shows that prompt-engineered LLM classification can support annotation at corpus scale for the target dimension, while motivation and strategy remain interpretive dimensions that require human reading of context. Third, it describes status deflation as a public move that uses a platform's visible achievement displays as its raw material, and it links that move to specific affordances rather than to social comparison in general. Fourth, it derives moderation implications from the behavior itself, namely that detection has to read target and rhetorical form together and that responses have to separate status-based degradation from ordinary criticism.

\section{Related Work}

\subsection{Psychological Foundations of Online Trolling}
Research on online trolling has evolved from descriptive accounts of deceptive provocation \cite{Ref61} toward sophisticated theoretical models of its psychological underpinnings. The Dark Tetrad of personality, comprising narcissism, Machiavellianism, psychopathy, and everyday sadism, has been established as a robust predictor of trolling propensity \cite{Ref36,Ref41}. Individuals elevated on these traits derive gratification from causing psychological distress in others, finding online environments uniquely suited to this pursuit \cite{Ref36}. Subsequent work has refined this picture:  \cite{Ref10} demonstrated that while Dark Tetrad traits remain core predictors, deficits in empathy, particularly affective empathy, are amplified within computer-mediated contexts \cite{Ref11}. The online disinhibition effect provides a complementary theoretical lens: reduced social presence and attenuated feedback cues lower behavioral inhibitions, creating conditions under which antisocial impulses are more readily expressed \cite{Ref60}. Contemporary research has further demonstrated that platform-specific design features, including ephemeral content, algorithmically curated feeds, and visibility metrics, moderate the strength of these disinhibition effects across different digital ecologies \cite{Ref55,Ref60}.

Crucially, trolling is not solely a function of stable dispositional traits; situational and contextual factors play an equally decisive role. \cite{Ref39} demonstrated through a large-scale analysis of comment sections on CNN and Reddit that ordinary users can exhibit trolling behavior when exposed to negative mood triggers and prior trolling in a discussion thread, directly challenging the assumption that trolling is exclusively driven by personality pathology. Subsequent work has shown that community norms, moderation practices, and interaction dynamics fundamentally shape both the perception of and response to trolling behaviors \cite{Ref54,Ref62}. \cite{Ref17} further argued that trolls often weaponize emotional responses to gain a sense of social control or as a coping mechanism for social exclusion. The emergence of LLM-mediated communication introduces new complexities: \cite{Ref48} synthesized a comprehensive taxonomy of risks associated with AI-generated content, highlighting how automated systems can both amplify existing trolling dynamics and create novel vectors for antisocial behavior that are not captured by traditional trait-based models.

\subsection{Social Comparison, Status Anxiety, and Digital Culture in China}
The lifestyle-sharing architecture of platforms like Xiaohongshu systematically triggers upward social comparison \cite{Ref3,Ref63}. Social comparison theory \cite{Ref42} posits that individuals evaluate their self-worth by comparing themselves with others, a process that has been radically intensified by algorithmic content curation, which amplifies status-signaling content while stripping away contextual information about its representativeness \cite{Ref63}. This dynamic is particularly acute in the Chinese internet environment, where it converges with the cultural phenomena of ``Involution'' (Neijuan) and ``Lying Flat'' (Tangping), socio-cultural responses to intensifying competition and diminishing returns on traditional meritocratic investment \cite{Ref65,Ref66}. Algorithmic amplification of status-related content on lifestyle platforms demonstrates how platform design can inadvertently intensify social comparison and competitive discourse at scale \cite{Ref53,Ref65}.

We conceptualize trolling in this context as a form of status negotiation within the attention economy \cite{Ref64}. Curated lifestyles and achievement displays generate new axes of social friction, and trolling functions as a symbolic challenge to perceived aesthetic and social capital, a dynamic that echoes earlier accounts of user-generated participation as productive, yet often contentious, digital labor \cite{Ref64}. This framework yields what we term ``Status Deflation,'' a communicative strategy aimed at reducing the perceived value of others' achievements through verbal attacks, thereby restoring psychological equilibrium in the face of relative deprivation \cite{Ref3}. Platform-specific affordances, including visual-first interfaces and personalized recommendation algorithms, exacerbate status anxiety by clustering high-achievement content and facilitating continuous social comparison \cite{Ref53,Ref65}. The intersection of platform design with China's socio-economic conditions, particularly the diminishing returns of traditional meritocracy in an increasingly credentialist society, creates fertile ground for trolling as an expression of structural frustration \cite{Ref66}.

Status deflation overlaps with downward social comparison, but the two constructs predict different things. Downward comparison is an evaluative act that a person performs for themselves, typically to restore self-worth after an upward comparison \cite{Ref3,Ref42}. Status deflation is an addressed, public act: it is performed in a comment that others can read, and its force depends on an audience accepting the reduction as credible. The construct therefore predicts that the attack should be shaped by what a platform makes visible and countable. On Xiaohongshu, achievement is legible through ranked credentials, named employers, and engagement counts that followers can see, and each of these supplies a warrant for disputing legitimacy. This is why the hostility we observe is rarely diffuse resentment of success and is usually an argument mounted against a specific, publicly legible marker.

\subsection{Computational Detection and the {LLM} Paradigm}
The challenge of automated trolling detection lies in its rhetorical opacity: trolling frequently employs sarcasm, irony, and indirect aggression specifically designed to evade keyword-based filters \cite{Ref1}. Early approaches relied on supervised machine learning with hand-crafted lexical and syntactic features, but these methods consistently underperformed when faced with the contextual nuance and linguistic creativity characteristic of trolling \cite{Ref40}. Surveys of hate-speech and offensive-language detection further show that linguistic complexity and cultural specificity remain major barriers to automated moderation, particularly when classifiers must distinguish hostility from legitimate criticism \cite{Ref67}.

The introduction of Transformer-based architectures fundamentally shifted this landscape \cite{Ref28}. Pre-trained language models such as BERT \cite{Ref25} demonstrated that contextualized word representations could capture linguistic subtleties, including sarcasm and indirect aggression, that surface-level models missed \cite{Ref19,Ref45}. Scaling these models has been driven by systematic empirical advances: \cite{Ref46} established scaling laws for compute-optimal training, \cite{Ref47} documented emergent reasoning abilities at scale, and instruction-tuning paradigms \cite{Ref50} dramatically improved models' ability to follow complex reasoning prompts. Together, these advances made LLMs viable for nuanced classification tasks, including distinguishing between sarcastic provocation and genuine criticism in Chinese social media contexts.

Recent work confirms that advanced LLMs such as DeepSeek-V2 and DeepSeek-R1 can effectively capture ironic strategies within Chinese discourse, and LLM-based approaches have demonstrated strong performance in analyzing Chinese social media content across diverse domains \cite{Ref6,Ref49,Ref58} and significantly outperform traditional classifiers for toxicity detection in low-resource linguistic settings \cite{Ref12,Ref25}. Newer benchmarks for toxic Chinese content further indicate that detecting indirect, context-dependent hostility requires models that attend to pragmatic cues beyond surface polarity \cite{Ref68}. \cite{Ref45} analyzed the structural propagation patterns of hate speech, revealing predictable diffusion cascades amenable to early intervention. Building on these advances, this study applies DeepSeek-V2 with a prompt-engineered protocol to achieve high-precision automated classification of 60,823 comments, addressing semantic nuances that traditional keyword filtering and earlier NLP approaches could not handle \cite{Ref19,Ref25}.

\subsection{Platform Governance and Policy Evolution}
Trolling represents not merely individual misconduct but a systemic challenge to the integrity of online public discourse \cite{Ref23,Ref16}. In multilingual and multicultural environments, targeted trolling directed at specific identity groups has become a significant governance concern \cite{Ref23,Ref54}, as the harms of online harassment extend beyond individual targets to chill public participation and degrade civic discourse more broadly \cite{Ref69}. Platform governance has historically relied on reactive, post-hoc moderation; however, \cite{Ref35} documents an industry-wide shift toward proactive algorithmic intervention, where automated systems preemptively flag or remove content before human review. The rise of generative AI introduces further complexities: LLM-augmented moderation systems must contend with the growing scale of content alongside ethical challenges of automated censorship, cultural bias, and freedom of expression \cite{Ref48,Ref51}.

Within the Chinese regulatory landscape, the ``Provisions on the Governance of the Network Information Content Ecosystem'' exemplifies a broader trend toward systemic platform accountability and proactive content management \cite{Ref34}. This trajectory parallels global developments, from the European Union's Digital Services Act to China's content governance framework, as jurisdictions worldwide grapple with the fundamental tension between free expression and user safety \cite{Ref30,Ref51}. This study responds directly to calls for empirical evidence on platform governance from non-Western perspectives \cite{Ref52,Ref54}, providing a data-driven account of how trolling manifests within the specific socio-technical context of Chinese lifestyle-sharing platforms, an ecosystem whose governance challenges are shaped by distinct cultural, regulatory, and platform-specific dynamics.

CSCW research on moderation has shown that responses to harassment are distributed across people, tools, and community norms. Work with targets of harassment shows that support practices are organized around the harms people actually experience, and that classification schemes decide which harms a platform can see at all \cite{Ref69}. Studies of moderator tooling show that volunteer moderators do interpretive work which automation cannot replace, and that algorithms are adopted when they fit existing community rules \cite{Ref70,Chandrasekharan2019}. Research on proactive moderation finds that moderators already intervene before content is posted, which suggests that design should support anticipation and not only reaction \cite{Schluger2022}. Field evidence further indicates that lightweight norm-based interventions can reduce harassment and increase participation without centralized enforcement \cite{Matias2019}. This paper approaches that literature from the other direction: rather than asking how a platform should respond to hostile content, it asks what the hostile content is doing, so that a response can be aimed at the behavior and not at a keyword list.

\section{Method}\label{sec11}

\begin{figure*}[!tbp]
\centering
\includegraphics[width=\textwidth]{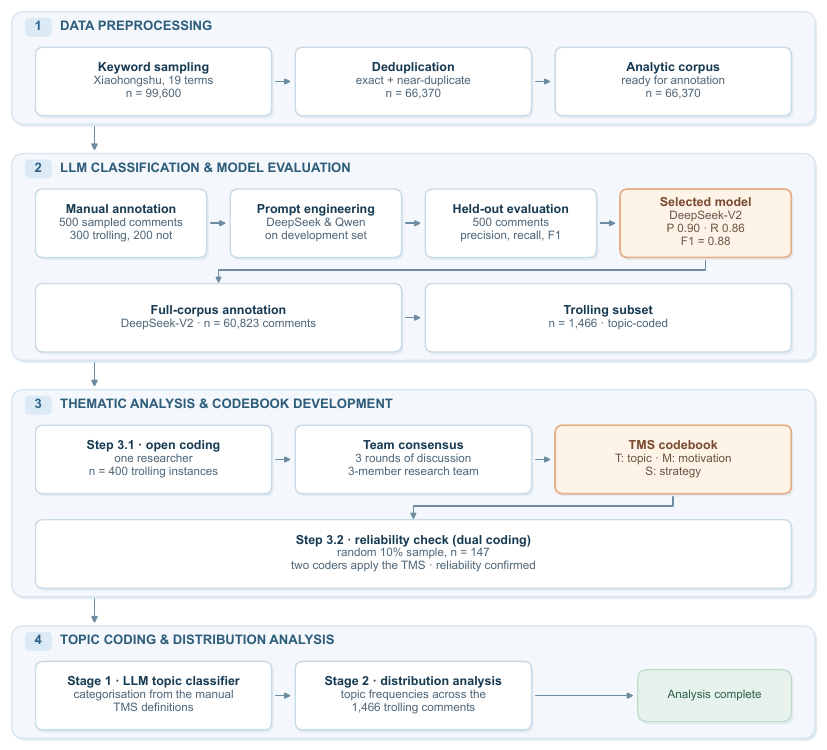}% 140 mm design width: keeps 6 pt figure type at 1:1
\Description{Workflow diagram showing a four-phase pipeline: (1) data collection and preprocessing, (2) LLM-based trolling classification with model evaluation, (3) thematic analysis with iterative human coding and codebook development, and (4) LLM-assisted topic coding and corpus-level distribution analysis.}
\caption{Workflow for LLM-assisted trolling behavior analysis. The pipeline encompasses: (1) data collection and preprocessing; (2) LLM-based trolling classification with model evaluation; (3) thematic analysis and codebook development through iterative human coding; and (4) LLM-assisted topic coding and distribution analysis.}
\label{fig:workflow_diagram}
\end{figure*}

This study used a mixed-methods design to examine how trolling is expressed on Xiaohongshu, a Chinese lifestyle-sharing platform. The design combined a targeted keyword-based crawl, human annotation, prompt-engineered LLM classification, and qualitative thematic analysis. The methodological sequence is summarized in Figure~\ref{fig:workflow_diagram}.

\subsection{Defining Trolling}

We define trolling as deliberate, antagonistic communication whose primary pragmatic function is to provoke, mock, degrade, or invalidate another user or a social category represented by that user \cite{Ref61,Ref39}. A comment could therefore qualify as trolling when the target was the author, the author's post or achievement, or a group constructed through the post. Explicit author-directed abuse was not required, and a hostile comment could be counted when it redirected the discussion toward degrading a person, institution, or identity represented in the post.

The classification rules separated trolling from good-faith criticism using the comment's dominant communicative action rather than its surface tone. Comments were classified as non-trolling when they offered reasons, engaged with the substance of a claim, requested evidence without presuming bad faith, or preserved a pathway for continued discussion. Comments were classified as trolling when hostility, ridicule, or categorical invalidation was the primary function, particularly when the comment attacked personal worth, assumed fraud or incompetence, or escalated from evaluating a claim to discrediting its author. Mixed cases were resolved according to the dominant function.

This definition also specified how to treat sarcasm. Sarcasm or irony without degradation, including playful teasing that remained affiliative or clearly invited reciprocal humor, was not classified as trolling. Sarcasm that concealed hostility, mocked the target, or reduced the value of an achievement was classified as trolling because the indirect expression performed the same antagonistic function as overt insult. Because indirect forms often depend on interactional context, annotators and the classifier received the original post and the parent comment when a comment was a reply.

\subsection{Data Collection and Preprocessing}

Data were collected in June 2025 with a custom keyword-based crawler that retrieved publicly visible posts and their comments from Xiaohongshu. The crawler used 19 Chinese search terms, translated here as 985, big tech job, child sharing, academic paper, competition, overseas travel, college life, publication, dog daily, PhD graduation, study abroad, pet, beauty photo, pet daily, paper publication, citation, award, joy sharing, and beautiful moment. The terms were selected through group discussion after a preliminary scan of platform discourse and represented five broad domains: academic and education, career development, lifestyle and leisure, social relations, and personal characteristics. The query was applied to public post titles, post text, and hashtags, and comments and replies associated with retrieved posts were collected.

The crawl produced 99,600 raw comment records across the keyword strata. The comment timestamps represented activity from July 2023 through June 2025. For each post, the crawler collected the publicly available comment pages, including top-level comments and nested replies. Comment identifier, source post identifier, parent-comment identifier when applicable, author identifier, timestamp, and engagement metadata were retained to preserve the interactional structure of each discussion. Author identifiers were used only for deduplication and counting and were not reported in the analyses.

Cleaning removed 38,777 records, leaving a final analytical corpus of 60,823 unique comments, or 61.1\% of the raw records. Removals included repeated keyword hits, exact duplicates, empty or non-textual records.

The final corpus contained 60,823 comments distributed across the 19 keyword-defined sampling strata. The corpus was nested within 967 source posts created by 926 unique post authors and included 51,029 unique commenters. These discussions formed 48,165 top-level discussion threads, and 12,568 comments were replies linked to a parent comment.

Because data were obtained through keyword search rather than a personalized content feed, the corpus does not reproduce the recommendation sequence experienced by any individual user. Search results may also be shaped by platform relevance, popularity, and pagination. We therefore treated the corpus as a keyword-stratified purposive sample of discourse around selected themes, and we restricted quantitative claims to patterns within that frame. The frame is deliberately status-heavy, because the study asks how hostility is organized when achievement is on display. That choice makes the corpus suitable for describing behavior inside achievement-oriented discourse, and it makes the corpus unsuitable for ranking platform topics by how troll-prone they are. Comparisons across strata are therefore reported as descriptions of the sample, and the behavioral claims rest on coding of the trolling comments rather than on the density contrasts. Collection was limited to publicly visible content; private messages, login-restricted content, and account-level data were not accessed.

\subsection{Human Annotation and Model-Based Classification}

\subsubsection{Human Annotation and Adjudication}

The human reference labels for model development and evaluation were produced by two Chinese-English bilingual researchers familiar with Xiaohongshu discourse. The lead annotator was a native Mandarin speaker. Annotators applied the trolling definition and inclusion and exclusion rules described above. They could consult the original post and the parent comment when evaluating replies, and they were instructed to classify a comment according to its dominant function rather than isolated keywords.

The development set contained 500 comments, including 300 trolling and 200 non-trolling examples, and was used to refine the instruction prompt. A separate held-out test set contained 500 manually labeled comments and was not used during prompt development. For the development and test sets, agreement between the two annotators yielded a Cohen's kappa of 0.822. Disagreements were resolved through discussion, and the adjudicated labels were treated as the human reference standard. No model weights were updated.

\subsubsection{Model Selection and Prompt Engineering}

We compared DeepSeek-V2 and Qwen2.5-Max under the same prompt-engineered protocol. The instruction specified the trolling definition, inclusion and exclusion rules, available post and parent-comment context, and the required output fields. The prompts requested a binary label and a brief explanation of the reasoning supporting that label. Including this reasoning field improved model performance during prompt development.

\subsubsection{Performance Evaluation and Model Selection}

Model predictions were compared with the adjudicated human labels on the held-out test set. We calculated precision, recall, and F1 for the trolling class. DeepSeek-V2 achieved a precision of 0.90, recall of 0.86, and F1 of 0.88, outperforming Qwen2.5-Max, which achieved a precision of 0.76, recall of 0.72, and F1 of 0.74. DeepSeek-V2 was therefore used to classify all 60,823 comments in the final corpus. We refer to the resulting 1,466 positive comments as LLM-classified trolling comments.

\subsection{Thematic Analysis and Codebook Development}

To characterize the content, motivation, and rhetorical form of the identified trolling, we conducted a structured thematic analysis on a stratified random sample of LLM-classified trolling comments. One researcher performed inductive open coding on 400 trolling instances to derive an initial set of categories. Through three rounds of discussion and consensus building within the three-member research team, the initial scheme was refined, consolidated, and organized into the Topic-Motivation-Strategy (TMS) codebook.

The final codebook contained three dimensions. The Topic (T) dimension captures the primary target or subject of the attack, such as T1 Academic Achievement or T2 Institutional Background. The Motivation (M) dimension captures the inferred dominant impetus behind the comment, such as M1 Asserting Superiority, M2 Seeking Attention, or M3 Regional Discrimination. The Strategy (S) dimension captures the rhetorical or linguistic form through which hostility is enacted, such as S1 Sarcasm and Irony, S2 Belittling and Insulting, or S3 Negation and Questioning. Each trolling comment was assigned one dominant code within an applicable dimension. Although multiple codes could be observationally relevant, the dominant-code rule preserved the analytic distinction between categories and made the codebook usable for independent coding.

To assess reliability, the finalized codebook was applied independently by two bilingual researchers to a randomly selected sample of 147 trolling instances. Both coders assigned Topic, Motivation, and Strategy codes to every instance. Inter-coder reliability, computed with Cohen's kappa, was 0.816 for Topic, 0.804 for Strategy, and 0.842 for Motivation. All disagreements were resolved through consensus discussion before the codebook was applied in later analyses.

After the codebook was finalized, DeepSeek-V2 applied the Topic definitions to all 1,466 classified trolling comments, which allowed the distribution of targets to be described at corpus scale. The Motivation and Strategy dimensions were deliberately not scaled in the same way. Both require reading stance, intention, and irony against the surrounding thread, and we did not establish that a classifier could recover them at acceptable reliability; assigning them automatically would have produced counts that look quantitative while resting on unverified inference. Motivations and strategies are therefore the qualitative core of this study, grounded in the dual-coded sample of 147 instances and in representative quotations, and they are reported as interpretive findings rather than as prevalence estimates. This division of labor is a design decision about what each dimension can support, not a defect of the pipeline.

Quotations in the Results were translated from Chinese into English by the research team. Translations preserve the hostile function of each comment rather than reproducing culturally specific wording literally. User identifiers are not reported.

\section{Results}\label{sec2}

This study presents an integrative analysis of trolling as a communicative practice on Chinese social media, combining corpus-level classification with qualitative coding of targets, motivations, and strategies.
The results follow a single analytic progression rather than a set of isolated modules. We first describe where trolling appears within the sampling frame, then analyze the three dimensions of the TMS taxonomy in separate sections. The Topic section examines what is attacked, the Motivation section examines why users attack, and the Strategy section examines how hostility is phrased. We then describe how the fourteen targets distribute across the 1,466 classified comments, so that the qualitative account can be read against what the corpus contains.

\subsection{Where Trolling Appears Within the Sampled Strata}\label{sec3}

The classifier marked 1,466 of the 60,823 comments as trolling.
Within the sampled strata these comments were unevenly distributed, and Table~\ref{tab:trolling_distribution} reports that unevenness as a description of the corpus.
We read the table as evidence about which contexts host hostile engagement in this sample, and not as a ranking of platform topics.

\begin{table*}[!tbp]
\centering
\caption{Distribution of trolling comments by topic keywords. ``Percentage'' is calculated as the number of trolling comments divided by the total comments within that thematic category; the Total row reports trolling comments divided by the final analytical corpus of 60,823 comments.}
\label{tab:trolling_distribution}
\begin{tabular}{lcccc}
\toprule
Keyword & Trolling Count & Total Comments & Percentage (\%) \\
\midrule
985               & 358  & 5088  & 7.04 \\
Big Tech Job      & 201  & 3238  & 6.21 \\
Child Sharing     & 153  & 5485  & 2.79 \\
Academic Paper    & 95   & 4668  & 2.04 \\
Competition       & 93   & 1990  & 4.67 \\
Overseas Travel   & 88   & 8001  & 1.10 \\
College Life      & 84   & 4301  & 1.95 \\
Publication       & 67   & 1482  & 4.52 \\
Dog Daily         & 59   & 3759  & 1.57 \\
PhD Graduation    & 55   & 4075  & 1.35 \\
Study Abroad      & 40   & 2516  & 1.59 \\
Pet               & 38   & 4066  & 0.93 \\
Beauty Photo      & 30   & 4771  & 0.63 \\
Pet Daily         & 28   & 765   & 3.66 \\
Paper Publication & 26   & 1568  & 1.66 \\
Citation          & 21   & 2337  & 0.90 \\
Award             & 15   & 1224  & 1.23 \\
Joy Sharing       & 8    & 592   & 1.35 \\
Beautiful Moment  & 7    & 897   & 0.78 \\
\midrule
Total             & 1,466 & 60,823 & 2.41 \\
\bottomrule
\end{tabular}
\end{table*}

\begin{figure}[!htbp]
\centering
\includegraphics[width=0.90\columnwidth]{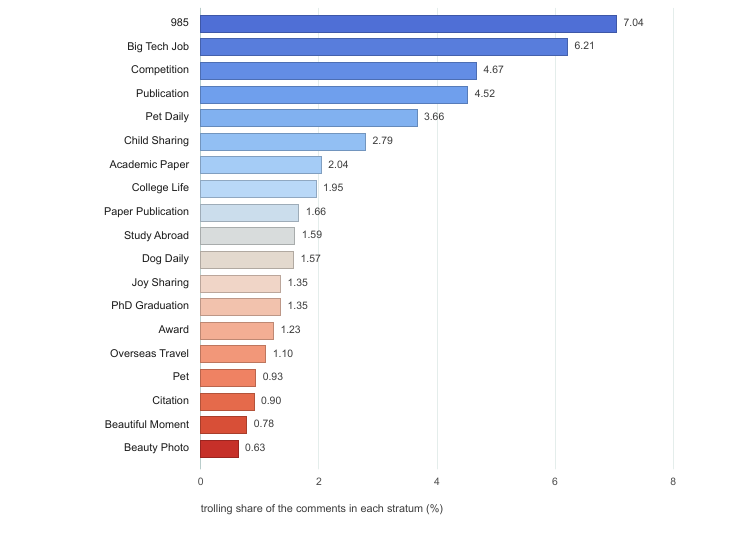}
\Description{Horizontal bar chart showing the distribution of trolling comments across topic keywords. Percentage values indicate the proportion of trolling comments within each thematic category.}
\caption{Distribution of trolling comments across topic keywords. Percentages express how much trolling each keyword stratum contains, relative to the number of comments in that stratum.}
\label{fig:trolling_keyword_distribution}
\end{figure}

The three strata with the largest absolute counts were 985-Elite University Culture (358 comments, 24.4\% of the 1,466 trolling comments), Big Tech Job (201, 13.7\%), and Child Sharing (153, 10.4\%). Together they supplied about half of the trolling comments in the corpus.

Table~\ref{tab:trolling_distribution} reports all keyword strata in the final analytical corpus; as the Total row shows, these strata contain 1,466 trolling comments among 60,823 total comments.

Trolling density, computed within each stratum, orders the sampled contexts slightly differently: 985-Elite University Culture (7.04\%), Big Tech Job (6.21\%), and Competition (4.67\%) carry the highest proportions, while positive or neutral lifestyle strata such as Joy Sharing and Beautiful Moments carry the lowest.
Because the strata were selected for their status-related content, these proportions describe how much hostility each sampled context contained.
They cannot be read as the probability that a given platform topic attracts trolling, because topics outside the sampling frame were never observed.
We therefore treat the pattern as a lead for the behavioral analysis that follows and not as an answer in itself.

Keywords are coarse proxies for what a comment is doing, and the same surface topic can host different interactional goals and different rhetorical forms.
The density pattern indicates where to look; it does not indicate what commenters are doing when they attack.
We therefore move from context to conduct and code the 1,466 comments for the targets, motivations, and strategies that constitute trolling as a practice.

\subsection{Thematic Targets of Trolling (T)}\label{sec:topics}

To map out the thematic landscapes that catalyze hostile online engagement, we performed an inductive qualitative taxonomy on the identified corpus. This interpretive framework uncovers fourteen distinct empirical categories (T1 to T14) that define the concrete substantive targets of trolling behavior.

To contextualize these targets within broader sociological dynamics, we synthesized the fourteen empirical categories into five core macro-thematic domains. The Academics and Education domain aggregates Academic Achievement (T1), Institutional Background (T2), and Competitions (T10), centering on scholastic credentials and institutional pedigree. Trolling within this cluster aggressively enforces elitist, hyper-competitive benchmarks and strips non-elite or average achievers of their legitimacy. For instance, an attack targeting university tiers (T2) retorted with a categorical claim, other comments declared that examination success simply reflected low competence (T1), and another comment dismissed competitive credentials altogether (T10).

\begin{quote}
T2. ``a 211 is much stronger than a 985, so everyone should apply to 211s and leave the 985s for the stupid.''

T1. ``you do not need to review for the medical licensing exam, only to grind practice questions; if you fail, you are simply bad.''

T10. ``what is the use of a pile of watered-down competitions? A stack of English contest certificates is not worth a 600-plus score on CET-6.''
\end{quote}

The hierarchy enacted in this cluster is not only about institutional rankings. Comments treat admission into an elite institution as evidence of moral and cognitive worth, so that a student from a lower-ranked university who produces academic work is suspected of buying credentials, while a student who fails is mocked for personal incompetence. These moves align with a broader discourse in which educational achievement has become both a scarce resource and a highly visible site of competition \cite{Ref65,Ref66}. From the perspective of status deflation, the object of attack is less the poster as an individual than the category of achievement that the poster represents. Mocking the medical licensing exam denies that practical qualification has intrinsic value; dismissing watered-down competitions denies that competitive signaling deserves recognition. Together, these comments render elite education unstable as a source of status because every route to recognition can be reclassified as bought, inflated, or unworthy.

The Career Development domain, which consists of Career and Employment (T3) and Salary Level (T14), reflects intense friction surrounding professional upward mobility and structural precarity. Trolls here routinely exploit pervasive anxieties about corporate labor and economic vulnerability, shifting the focus from individual capability to precarious systemic survival. This is illustrated by comments targeting the replacement of older workers (T3) and by dismissals of advertised income (T14).

\begin{quote}
T3. ``No, find ten thousand young beasts of burden and fire twenty thousand old ones.''

T3. ``if you do not do this job, plenty of other people are waiting to do it.''

T14. ``They post 28,000; in reality, they would not even pay 28.''
\end{quote}

Career-related comments differ from academic comments in an important way: they treat income and employment as indicators of systemic risk rather than individual merit. A salary number is attacked not primarily because it is implausible, but because it implies life chances that commenters perceive as structurally unavailable to most users. The metaphors of disposable labor and waiting replacements reduce professional success to a temporary position in a queue, while the mocking of a single income claim denies that stable reward can accompany demanding work. This reading helps explain why such comments target both high-status career displays and modest labor conditions: either can be presented as evidence that the labor market rewards luck, hierarchy, or exploitation rather than effort. The emotional force of these comments lies in their ability to convert one user's career update into an occasion for articulating collective precarity \cite{Ref65}.

The Lifestyle domain addresses personal choices, consumption habits, and leisure, spanning Overseas Travel (T5), Travel (T6), and Life Sharing (T12). Hostile responses in this cluster typically frame mundane self-documentation as a deliberate cultivation of relative deprivation. Authors are frequently accused of performative vanity or seeking unearned validation, as shown in an aggressive reaction to an ordinary daily routine post (T12). Related comments ridiculed the material baseline itself (T12) and mocked the editing of travel photos (T6).

\begin{quote}
T12. ``Did you not post enough on your WeChat Moments, so you came here to post it again?''

T12. ``renting a 1,000-yuan-a-week apartment and calling it a disastrous start means the young generation has grown up in a honeypot and treats every setback as a cliff.''

T6. ``filter seven or eight meters thick.''
\end{quote}

Lifestyle posts provoke not because ordinary life is offensive, but because documenting it invites judgments about whether one's resources, choices, and emotional expectations meet platform standards. Negative comments reframe routine self-presentation as attention-seeking, reframe modest living standards as evidence of sheltered privilege, and reframe travel photography as deceptive editing. In each case, the commenter positions themselves as someone who can see through the post and who possesses a more realistic standard of comparison. The use of an expensive housing figure, for instance, does more than dispute affordability; it constructs a generational boundary between those who understand hardship and those who have been protected from it. Lifestyle trolling therefore operates as a form of social auditing in which personal documentation becomes public evidence of one's place in a status hierarchy \cite{Ref3,Ref63}.

The Social Relations domain centers on interpersonal expectations, group identity, and social norms, grouping Regional Discrimination (T7), Family and Parenting Views (T9), and Emotional Negation (T11). Trolling here operates by directly exploiting deeply embedded relational or cultural vulnerabilities. For instance, when a user sought support by expressing emotional exhaustion (T11), hostile responses dismissed the post. Attacks on family-sharing posts (T9) similarly shifted from the child to the parent, while regional sarcasm was compressed into one-line dismissals (T7).

\begin{quote}
T11. ``pretty good; are you not still alive?''

T11. ``seeing you this lonely makes me happy.''

T9. ``Photoshopped beyond recognition and the child used to chase traffic.''

T7. ``I was excited for a moment, then I saw Beijing, and I gave up.''
\end{quote}

This cluster shows how trolling borrows the moral vocabulary of everyday relationships. Attacks on emotional expression treat distress as an imposition on other users rather than as a legitimate need for support; attacks on child-sharing treat parenting as a public performance that should conform to normative standards of modesty; attacks on regional identity map personal worth onto birthplace and transform a single post into an occasion for collective stereotyping. These comments are particularly difficult to moderate because they can be framed as ordinary social commentary or tough love rather than explicit harassment. Yet their cumulative effect is to teach users which emotions, family arrangements, and regional identities are safe to display and which will be punished, reinforcing narrow norms of self-presentation in public digital spaces \cite{Ref52,Ref54}.

The Personal Characteristics domain encompasses unalterable or highly personal traits, capturing Pets (T4), Appearance and Image (T13), and Personal Ability (T8). Malicious behavior here favors unmitigated ad hominem devaluation designed to disrupt the target's cognitive or bodily confidence. A prime manifestation involves direct attacks on the target's ability (T8). Comparable devaluation extended to appearance (T13) and to pet content (T4).

\begin{quote}
T8. ``being able to write this article means you are doomed never to do any serious work in your life.''

T13. ``if you were really that good-looking, you would have debuted in entertainment long ago.''

T4. ``the dog was so scared its tail was tucked between its legs, and it was not even on a leash.''
\end{quote}

Attacks on personal characteristics shift status competition from social institutions to qualities perceived as intrinsic to the person. Because appearance, intelligence, and even pet ownership are treated as evidence of one's value, these comments can inflict more direct psychological harm than critiques of a university or employer. The recurring pattern is to deny the poster's right to self-presentation: a photograph is called inauthentic, an intellectual contribution is called worthless, and care for an animal is called exploitative. These attacks may be especially consequential on Xiaohongshu, where visual self-presentation is central to user participation. They also point to an important moderation challenge, because body shaming and ability-based insults are often embedded in brief, colloquial comments that do not rely on profanity and therefore may escape keyword-based filters \cite{Ref68}.

Two further examples from the corpus illustrate the brevity and directness of such attacks.

\begin{quote}
T2. ``I am not even treated as a person at this school.''

T10. ``The ticket purchase address and IP are different; this is false advertising.''
\end{quote}

Rather than operating as fragmented rhetorical targets, the topic framework reveals a dominant and systematic pattern in this corpus: the clearest concentration of trolling centers on sensitive nodes of social comparison, status negotiation, and hyper-competitive meritocratic ideals. At the same time, attacks on regional, familial, emotional, and personal vulnerabilities indicate that status deflation is a leading pathway rather than an exhaustive account of all trolling.

Table~\ref{tab:full_taxonomy} summarizes the complete topic codebook.

\begin{table*}[!tbp]
\centering
\footnotesize
\caption{Comprehensive taxonomy of trolling target topics (T1 to T14), including full definitions and representative examples translated from the analyzed Chinese social media corpus.}
\label{tab:full_taxonomy}
\begin{tabular}{p{0.8cm}p{2.3cm}p{5.2cm}p{4.1cm}}% acmsmall: 12.4cm + 8 x \tabcolsep fits \textwidth=395.8pt
\toprule
Code & Topic & Description & Example Context (Translated) \\
\midrule
T1 & Academic Achievement & Attacks on academic scores, Olympiads, research milestones (e.g., SCI papers), or graduate admissions. & ``An SCI paper from a non-985 master's student? Let's check how much your advisor paid for it.'' \\ \addlinespace
T2 & Institutional Background & Comparisons or denigration of specific universities, rankings, or tiers (e.g., Project 985/211 vs. local colleges). & ``Is a 211 degree even considered higher education nowadays? It's basically high school v2.0.'' \\ \addlinespace
T3 & Career \& Employment & Disparagement regarding job hunts, corporate culture (e.g., Big Tech), tech lay-offs, or government career paths (bianzhi). & ``Enjoying your 996 life at Big Tech? Let's see if you can still brag when you get laid off at 35.'' \\ \addlinespace
T4 & Pets & Speculations or attacks concerning pet ownership, animal welfare, or shared pet lifestyle content. & ``You are just using this stray dog as a prop to harvest user likes and generate traffic.'' \\ \addlinespace
T5 & Overseas Travel & Skepticism or disparagement regarding the feasibility, funding, or authenticity of studying/traveling abroad. & ``Going to a generic diploma mill overseas just to escape the domestic job market competition.'' \\ \addlinespace
T6 & Travel & Negative evaluation of domestic travel experiences, mocking scenic spots or claiming photos are heavily edited. & ``This scenic filter is doing some heavy lifting. The actual place looks like a shabby rural village.'' \\ \addlinespace
T7 & Regional Discrimination & Stereotyping and prejudiced attacks targeting users based on their geographic, provincial, or city origin. & ``Classic behavior from that specific province, always calculating and taking advantage of others.'' \\ \addlinespace
T8 & Personal Ability & Generalized ad hominem attacks directly questioning a user's fundamental intelligence, IQ, or cognitive skills. & ``With this logic and IQ, I highly recommend you delete the app and re-evaluate your life choices.'' \\ \addlinespace
T9 & Family \& Parenting & Judgment, moral gatekeeping, or derision targeted at family relations, parenting, or child-sharing (shai wa) behavior. & ``Stop turning your kid into an attention-seeking tool for your own social media validation.'' \\ \addlinespace
T10 & Competitions & Denigration of the selection mechanism, prestige, or participants' true capability in academic or professional contests. & ``This competition is completely pay-to-win. Everyone in the circle knows the awards are meaningless.'' \\ \addlinespace
T11 & Emotional Negation & Direct invalidation or mocking of the emotional states shared by the author, such as severe anxiety, burnout, or grief. & ``Imagine crying over a minor setback. Gen-Z kids are fragile snowflakes who can't handle real life.'' \\ \addlinespace
T12 & Life Sharing & Criticism of users documenting mundane daily routines, accommodation arrangements, or personal consumption habits. & ``Who cares about your cheap apartment rental routine? Stop treating your mundane life like a reality show.'' \\ \addlinespace
T13 & Appearance \& Image & Direct body-shaming, face-shaming, or mockery targeting an individual's physical appearance, physique, or aesthetic tastes. & ``Heavily photoshopped face. Show your raw camera picture if you actually have any confidence left.'' \\ \addlinespace
T14 & Salary Level & Extreme skepticism or ironic invalidating of shared income figures or promised corporate compensation tiers. & ``Advertised monthly packages of 28k are pure illusions. Post your actual tax sheets if you dare.'' \\
\bottomrule
\end{tabular}
\end{table*}

\subsection{Underlying Motivations for Trolling (M)}\label{sec:motivations}

To uncover the social and psychological drivers that compel users to engage in hostile behavior, we performed an inductive interpretive analysis of the classified comments.
This qualitative decoding produced a taxonomy of ten distinct motivational categories (M1 to M10). These categories describe the interpretive structure of the dual-coded sample and are not corpus-wide frequencies.

The motivation dimension is more inferential than the topic dimension because a single comment can express several impulses at once. During dual coding, each comment was assigned one dominant motivation, and disagreements were resolved through discussion rather than by averaging the two annotations. The quotations below should therefore be read as illustrations of the final consensus code rather than as proof that no secondary motive is present.

Rather than presenting isolated expressions of random online mischief, our interpretive framework demonstrates that these motivations operate within three cohesive socio-psychological clusters. The first cluster, intra-personal psychological drivers, isolates motivations rooted in individual emotional regulation and ego-defense mechanisms, including Asserting Superiority (M1), Seeking Attention (M2), Venting Negativity (M5), and Jealousy (M7). Trolling in this dimension serves as an immediate mechanism to alleviate personal anxiety or to deflate an author's perceived happiness, restoring the troll's internal psychological equilibrium. The following comments illustrate these intra-personal motives.

\begin{quote}
M5. ``the comment section is suffocating; if I had to do this, I would go and die tomorrow.''

M1. ``It is easy to prove that a top-tier 211 is equivalent to a top-tier 985 and that a top-tier 985 outranks a lower-tier 985.''

M5. ``So much drama over quitting a job.''

M7. ``Why does the comment section get so worked up when someone praises Wang Shun? Is everyone that jealous?''
\end{quote}

These intra-personal motives are not simply expressions of pathological sadism. In many comments, the object of attack is visibly connected to the troll's own source of anxiety, such as institutional rank, career transition, or lifestyle comparison. Venting comments use another user's post as a safe target for frustration that cannot be directed at the structural conditions producing it, while superiority comments attempt to restore self-worth by reclassifying another person's achievement as ordinary or fraudulent. This pattern is consistent with research showing that trolling can serve emotional regulation and social coping functions rather than only reflecting dispositional traits \cite{Ref36,Ref60}. The practical implication is that motive-based moderation cannot rely on a single hostile keyword; it requires enough context to recognize whether a comment is discharging frustration, asserting dominance, or performing envy.

The second cluster, inter-group sociological dynamics, comprises Regional Discrimination (M3), Group Polarization (M4), Anti-Elitism (M6), and Group Identity (M8). Here, malicious comments are deployed to challenge perceived institutional hierarchies or to mobilize collective resentment against subsets of users viewed as overly privileged. The following comments illustrate these inter-group dynamics.

\begin{quote}
M4. ``Only you seem to understand; everyone else is purely following the crowd to attack. Our cohort's postgraduate recommendation process has already begun to backfire.''

M6. ``Where is the academic brilliance? CNS? Just a second author.''

M3. ``studying in Australia is worse than not going at all; that place teaches nothing, wastes money, and is basically water.''
\end{quote}

Inter-group motives reframe an individual post as a boundary conflict. The commenter does not simply disagree with the author; they position themselves as a member of a group that is threatened by the author's group, whether that group is defined by university tier, region, class, or occupational status. The evaluative object is therefore less the post itself than the social category it represents. This is why comments in this cluster often use collective pronouns, group labels, and comparisons that reduce individuals to representatives of a stereotype. From a moderation perspective, these comments are difficult because they may contain no profanity and may even invoke legitimate complaints about inequality. Their hostility lies in the categorical logic: they deny individual variation and treat the author's visible success as evidence of group privilege \cite{Ref54,Ref68}.

The third cluster, structural cultural critique, comprises Social Context (M9) and Privilege Critique (M10), which channel broader systemic discontent or culturally entrenched prejudices. In these instances, individual lifestyle displays act as lightning rods for venting underlying structural frustrations regarding capital distribution, structural inequality, or systemic gender bias. The following comments illustrate how structural critique becomes attached to individual posters.

\begin{quote}
M10. ``If you live carefree, someone else is always carrying the weight as you move forward.''

M9. ``girls should not study this; the rules require every province to include one girl, but in most provinces only the province's top girl in mathematics or physics can take part.''
\end{quote}

Structural-cultural motives show that trolling can carry socially argumentative content rather than only raw abuse. Some comments articulate a coherent grievance about inherited advantage, gendered participation rules, or the mismatch between credentialism and economic opportunity. The hostile element lies in how the grievance is attached to a particular poster: the author is treated as a representative of a system and therefore as an acceptable target for punishment. Distinguishing this mode from legitimate critique is one of the most consequential tasks for platform governance. In our coding, a comment was classified as trolling when its primary function was to degrade or invalidate the poster rather than to advance a reasoned position. This distinction is subtle but actionable when the taxonomy is used with human moderators, who can examine the rhetorical target, the presence of group labels, and the comment's placement in the larger thread \cite{Ref69,Ref70}.

Crucially, these qualitative clusters align with the thematic contexts that carry the most trolling comments in the corpus.
Online hostility targeting corporate milestones or selective elite university admissions is rarely arbitrary; instead, it is systematically propelled by an overlapping matrix of anti-elitist resentment (M6), status-driven jealousy (M7), and institutional privilege critique (M10).
This convergence indicates that trolling behaviors serve as highly visible discursive safety valves through which users process structural anxiety, intense competition, and precarious social mobility within modern digital ecosystems.
Consequently, our findings argue for reframing digital trolling from individualized interpersonal toxicity to a complex, collective social phenomenon deeply embedded within broader sociological tensions.

The M section also reveals an important boundary condition for the TMS framework. Although the ten motivation categories are analytically distinct, they frequently combine in practice: a regional attack can simultaneously vent personal frustration and reinforce in-group solidarity, and an anti-elitist comment can express both anger at inequality and envy of individual success. The taxonomy is therefore best understood as a way of identifying the dominant motivational center of a comment while preserving the possibility of mixed motives. This flexibility matters for future automated annotation, because a model trained to output a single label may be more useful when it can also generate the reasoning that supports the label, as our prompt engineering results suggested in the classification stage.

Table~\ref{tab:full_motivations} summarizes the complete motivation codebook.

\begin{table*}[!tbp]
\centering
\small
\caption{Comprehensive taxonomy of trolling underlying motivations (M1 to M10), including full definitions and representative examples translated from the analyzed Chinese social media corpus.}
\label{tab:full_motivations}
\begin{tabular}{p{0.8cm}p{2.3cm}p{5.2cm}p{4.1cm}}% acmsmall: 12.4cm + 8 x \tabcolsep fits \textwidth=395.8pt
\toprule
Code & Motivation & Description & Example Context (Translated) \\
\midrule
M1 & Asserting Superiority & Belittling others to artificially elevate one's own status and gain a sense of achievement or security. & ``I completed this entire project during my sophomore year. It's really nothing to write home about.'' \\ \addlinespace
M2 & Seeking Attention & Deploying extreme, provocative, or controversial remarks solely to maximize visibility and harvest online engagement. & ``Unpopular opinion: anyone who shares their daily life here is just narcissistic and desperate for validation.'' \\ \addlinespace
M3 & Regional Discrimination & Systematically denigrating or stereotyping individuals based entirely on their regional, provincial, or city origin. & ``What do you expect? People from that province are hardwired to act this way. It's in their cultural DNA.'' \\ \addlinespace
M4 & Group Polarization & Deliberately weaponizing sensitive topics to incite ideological conflict and tribalism between different social groups. & ``The privilege gap is widening. People like the poster are actively hoarding resources from regular folks.'' \\ \addlinespace
M5 & Venting Negativity & Discharging personal real-world anxiety, anger, or existential frustration by attacking a post or user perceived as connected to the source of that frustration. & ``Another useless, repetitive post. This platform is becoming a toxic dump for absolute garbage content.'' \\ \addlinespace
M6 & Anti-Elitism & Resenting perceived social elites or top students, manifested through deliberate devaluation of their merit and efforts. & ``So-called top students are just test-taking machines. They lack real-world survival skills and basic empathy.'' \\ \addlinespace
M7 & Jealousy & Belittling others to achieve psychological equilibrium when confronted with achievements or happiness one lacks (``sour grapes''). & ``You look exhausted in that travel photo. Is forcing yourself to look happy overseas actually worth the money?'' \\ \addlinespace
M8 & Group Identity & Fortifying solidarity and a sense of belonging within a specific subculture by echoing its aggressive communal stance. & ``Let's be honest, all of us working-class people agree that posts like this are just subtle wealth-bragging.'' \\ \addlinespace
M9 & Social Context & Channeling broader structural societal frustrations or traditional prejudices (e.g., deeply ingrained gender biases). & ``Still prioritizing a son over a daughter in this day and age? The cultural backwardness here is astonishing.'' \\ \addlinespace
M10 & Privilege Critique & Challenging the legitimacy of successful groups by attributing their achievements to systemic or institutional privilege rather than merit. & ``You didn't win that competition because you're a genius; your parents simply bought you the access and exemptions.'' \\
\bottomrule
\end{tabular}
\end{table*}

\subsection{Rhetorical Strategies of Trolling (S)}\label{sec:strategies}

To delineate the communicative mechanisms that facilitate online hostility, we analyzed the concrete discursive and rhetorical tactics deployed across the corpus.
This qualitative micro-analysis led to the identification of seven primary rhetorical strategies (S1 to S7) that operationalize the interactional ``how'' of trolling engagement.

The strategies described in this section are likewise qualitative findings. They were identified through close reading of coded instances, and we report their forms and functions rather than their prevalence in the corpus.

Within the reliability-coded sample, Sarcasm and Irony (S1) and Belittling and Insulting (S2) stood out for their central role in hostile engagement.
Rather than operating in isolation, these two strategies frequently co-occur to amplify interpersonal degradation.
In these overlapping spaces, trolls weaponize highly sophisticated, cynical humor to mask direct hostility.
For instance, when deflating an author's celebration of corporate recruitment or career milestones, a comment deployed intricate structural irony (S1) to frame mass layoffs as corporate benevolence. Irony could also be compressed into a regional jab (S1) or into dismissive metaphors about competitions (S1). Conversely, when trolls favor immediate cognitive or bodily degradation, they discard ironic shields in favor of unmitigated ad hominem devaluation (S2). This overt hostility is pronounced in attacks targeting personal appearance or mundane self-presentation, and other S2 comments questioned a data-analysis account's competence outright.

\begin{quote}
S1. ``Nice: hire ten thousand cheap fresh graduates and fire ten thousand miserable 35-year-olds, increasing work intensity, saving costs, and advertising the rejuvenated team to the public. This is truly a living-water plan.''

S1. ``how filial of you, never leaving the province to see the world.''

S1. ``This kind of contest is like performing rites in a snail shell; it is only the amusement of a small group.''

S2. ``ugly and tacky.''

S2. ``too ordinary.''

S2. ``With this level of skill, how dare you run a data-analysis account?''
\end{quote}

The frequent pairing of S1 and S2 is not accidental. Sarcasm and irony permit hostility to be disavowed: the comment can be defended as humor or exaggeration if challenged. Direct insult removes that ambiguity and signals that the commenter is willing to escalate. This combination makes trolling versatile across different audiences. For platforms, it creates a difficult detection profile because the same thread may contain superficially positive mock-praise and openly abusive language, and neither can be interpreted reliably without knowing the object of attack and the norms of the community. The distribution of these two strategies in our coded sample also supports the claim that Chinese-language trolling is not uniformly coarse; much of it operates through culturally specific rhetorical indirection that generic toxicity classifiers are unlikely to capture \cite{Ref68}.

Further, the data exhibit a pervasive reliance on Negation and Questioning (S3), a strategy through which perpetrators systematically dismantle the authenticity, merit, or validity of an author's achievement under a veneer of objective skepticism.
By casting aggressive rhetorical doubt on selection mechanisms, peer-review standards, or competitive prestige, trolls actively undermine the target's credibility.
The following comments illustrate this skeptical posture.

\begin{quote}
S3. ``Even if no one makes it, what does that prove? One or two exceptional people represent nothing.''

S3. ``Quite a lot? You mean it is not enough, right?''

S3. ``Are you looking at the article? A year? Where did ten years come from?''
\end{quote}

Negation and questioning are the most difficult strategies to distinguish from legitimate criticism, because they borrow the visual grammar of intellectual inquiry. A comment can ask for evidence, question the reliability of a result, or challenge a dubious claim without containing any insult. In our corpus, the hostile function of S3 becomes visible in three features: the question presupposes fraud, the scope of the attack extends from a claim to the author's entire credibility, and the comment is placed in a thread where the author is already being treated as an impostor. Automated systems that rely only on surface markers will therefore under-detect this strategy. Instead, detection must consider the question's target, the prior conversational context, and whether the comment offers any pathway to legitimate discussion \cite{Ref25,Ref70}.

Two additional strategies appeared in less frequent but consequential forms. Provocation and Incitement (S4) was used to bait direct confrontation or to police in-group boundaries. Labeling (S6) reduced individuals or institutions to status stereotypes.

\begin{quote}
S4. ``Online everyone acts tough; offline everyone is timid. If someone is willing to meet offline, come to Jinan and make it real.''

S4. ``The most beautiful girls are from my Chaoshan region. Do not argue, because anyone who disagrees will be deleted.''

S6. ``A 211 in Beijing or Shanghai with a popular major is acceptable; the rest are not worth considering.''

S6. ``Some peers simply cannot stand seeing others do well.''
\end{quote}

Intimidation and Threats (S5) were less common but could still be explicit.

\begin{quote}
S5. ``Already reported.''

S5. ``I can take you out in seconds.''
\end{quote}

Although S4 and S6 appear less frequently than S1 through S3, they perform important boundary work. Provocation invites the target into an escalating exchange and can draw third-party users into the conflict, while labeling supplies a reusable category that future commenters can apply to similar posts. These strategies are especially consequential in high-engagement threads, where a single provocative comment may attract hundreds of replies. The small presence of S5 and S7 should not be interpreted as low severity: threat comments create fear even when infrequent, and sexual harassment can drive users away from public participation. We therefore preserve S5 and S7 in the taxonomy while limiting reproduced examples to those compatible with formal academic review standards \cite{Ref52}.

Together, these rhetorical clusters demonstrate that the discursive repertoire of digital trolling extends far beyond unstructured, reactive emotional outbursts.
Instead, it constitutes a deliberate, highly contextualized communicative framework designed to destabilize the social, intellectual, and emotional validation of peers within highly competitive social spaces.

Table~\ref{tab:full_strategies} summarizes the complete strategy codebook.

\begin{table*}[!tbp]
\centering
\small
\caption{Comprehensive taxonomy of trolling rhetorical strategies (S1 to S7), including full definitions and representative examples translated from the analyzed Chinese social media corpus.}
\label{tab:full_strategies}
\begin{tabular}{p{0.8cm}p{2.3cm}p{5.2cm}p{4.1cm}}% acmsmall: 12.4cm + 8 x \tabcolsep fits \textwidth=395.8pt
\toprule
Code & Strategy & Description & Example Context (Translated) \\
\midrule
S1 & Sarcasm and Irony & Expressing contempt, mockery, or dissatisfaction via words opposite to their literal meaning or through highly exaggerated metaphors. & ``Wow, a 985 degree! Truly the absolute pinnacle of human evolution and intelligence.'' \\ \addlinespace
S2 & Belittling and Insulting & Deploying direct ad hominem attacks, derogatory slurs, or insulting vocabulary to intentionally demean the poster. & ``This is pure loser behavior. Honestly, just delete your account and save whatever dignity you have left.'' \\ \addlinespace
S3 & Negation and Questioning & Utilizing aggressive rhetorical questions or cynical statements to challenge the authenticity, true capability, or merit of others. & ``Are we sure this is real life? Looks like 100\% pure Photoshop and attention-seeking fiction to me.'' \\ \addlinespace
S4 & Provocation and Incitement & Intentionally making extreme, polarizing remarks or issuing harsh challenges designed to anger others into toxic emotional arguments. & ``If you are already crying over this minor setback, just quit. Don't waste space in this industry.'' \\ \addlinespace
S5 & Intimidation and Threats & Issuing explicit or implicit warnings, soft doxxing threats, or ominous predictions to induce a sense of fear or compliance. & ``Keep bragging about your lifestyle online like this, and someone will eventually leak your real identity.'' \\ \addlinespace
S6 & Labeling & Reducing individuals to negative, sweeping group stereotypes (e.g., socioeconomic or corporate status) for generalized collective attacks. & ``Typical Big Tech corporate slave behavior. They blindly worship titles and completely lose their mind.'' \\ \addlinespace
S7 & Sexual Harassment & Employing inappropriate gendered innuendos, invasive personal prying, or coercive sexually suggestive comments. & ``Marry her and take her home; not bad at all.'' \\
\bottomrule
\end{tabular}
\end{table*}

\subsection{Distribution of Targets Across the Classified Corpus}\label{sec:topic_distribution}

\begin{figure*}[!tbp]
    \centering
    \begin{subfigure}[t]{0.56\textwidth}
        \centering
        \includegraphics[width=\linewidth]{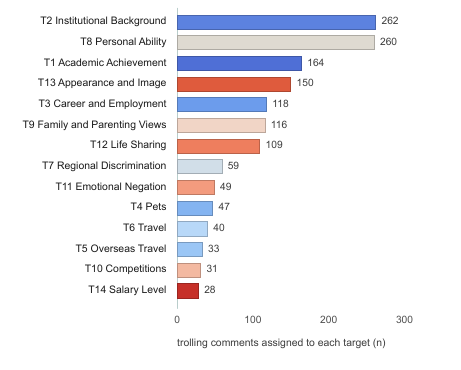}
        \caption{Frequency distribution of trolling comments across the fourteen topic categories (T1 to T14).}
        \label{fig:frequency_bar}
    \end{subfigure}
    \hfill
    \begin{subfigure}[t]{0.40\textwidth}
        \centering
        \includegraphics[width=\linewidth]{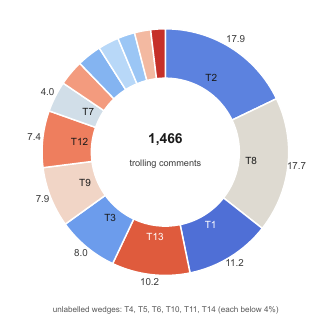}
        \caption{Proportional distribution of trolling comments across the topic categories (T1 to T14).}
        \label{fig:topic_pie}
    \end{subfigure}
    \Description{Two-panel figure showing the frequency count of trolling comments on the left and the proportional distribution across the fourteen topic categories on the right.}
    \caption{Frequency and proportional distribution of trolling comments across the fourteen topic categories (T1 to T14).}
    \label{fig:topic_distribution_combined}
\end{figure*}

Because the target dimension could be assigned at corpus scale, Table~\ref{tab:topic_stats}, Figure~\ref{fig:frequency_bar}, and Figure~\ref{fig:topic_pie} describe how the 1,466 classified trolling comments distribute across the fourteen targets.
Institutional Background (T2, 17.87\%) and Personal Ability (T8, 17.74\%) are the largest categories, followed by Academic Achievement (T1, 11.19\%) and Appearance and Image (T13, 10.23\%).
Read against the codebook, this ordering indicates that hostility attaches less to accomplishment as such than to the institutional and personal grounds on which an accomplishment is claimed.

\begin{table*}[!tbp]
\centering
\caption{Frequency and percentage of trolling comments across topic categories (T1 to T14).}
\label{tab:topic_stats}
\begin{tabular*}{13.5cm}{@{\extracolsep{\fill}}llcc@{}}
\toprule
Code & Thematic Target & Frequency (\(n\)) & Percentage (\%) \\ \midrule
T1  & Academic Achievement        & 164 & 11.19\% \\
T2  & Institutional Background    & 262 & 17.87\% \\
T3  & Career and Employment       & 118 & 8.05\%  \\
T4  & Pets                        & 47  & 3.21\%  \\
T5  & Overseas Travel             & 33  & 2.25\%  \\
T6  & Travel                      & 40  & 2.73\%  \\
T7  & Regional Discrimination     & 59  & 4.02\%  \\
T8  & Personal Ability            & 260 & 17.74\% \\
T9  & Family and Parenting Views  & 116 & 7.91\%  \\
T10 & Competitions                & 31  & 2.11\%  \\
T11 & Emotional Negation          & 49  & 3.34\%  \\
T12 & Life Sharing                & 109 & 7.44\%  \\
T13 & Appearance and Image        & 150 & 10.23\% \\
T14 & Salary Level                & 28  & 1.91\%  \\ \midrule
Total &                  & 1,466 & 100.00\% \\ \bottomrule
\end{tabular*}
\end{table*}

The ordering becomes more informative when the categories are read together. Institutional Background (T2) and Personal Ability (T8) together account for 35.61\% of all trolling comments in the classified corpus, and the four largest targets, adding Academic Achievement (T1) and Appearance and Image (T13), account for 57.03\%. If Career and Employment (T3) and Family and Parenting Views (T9) are included, the six most frequent targets account for 72.99\%. By contrast, Salary Level (T14, 1.91\%), Competitions (T10, 2.11\%), Overseas Travel (T5, 2.25\%), and Travel (T6, 2.73\%) occupy the lower end of the distribution despite appearing as prominent keyword strata in the earlier sampling frame. This discrepancy is important: the keyword-level table in Table~\ref{tab:trolling_distribution} measures trolling density within each sampled topic, whereas the taxonomy-level table measures how the 1,466 classified trolling comments are distributed across their dominant thematic targets. The two views answer different questions and should not be conflated. The taxonomy-level distribution also indicates that the presence of a status-related keyword is less important than whether the discussion actually invokes achievement, pedigree, or personal worth.

Three scope conditions accompany this reading. First, the counts reflect LLM-assigned target labels rather than human agreement on the full corpus, and the agreement reached on the reliability sample supports the codebook without removing annotation noise at scale. Second, the Motivation and Strategy dimensions were not applied to all 1,466 comments. Both require reading stance, intention, and irony against the surrounding thread, and we treat them as the qualitative core of the study rather than as scalable labels. Third, the distribution describes what the classified corpus contains, so it should not be read as a prevalence estimate for the platform or for Xiaohongshu as a whole. Extending annotation to all three dimensions, with a classifier validated against human codes, is a direct avenue for future work.

\section{Discussion}\label{sec12}

Trolling on Chinese lifestyle-sharing platforms is patterned and culturally embedded rather than random, while regional discrimination, emotional negation, and direct harassment also constitute distinct pathways in the taxonomy. The results connect three levels of analysis: the contexts in which hostility appears within the sampled frame, the interpretive structure of the TMS taxonomy, and the distribution of targets across the classified comments. Together, these levels indicate that status-related trolling works as a discursive response to visible achievement, competitive pressure, and perceived inequality in a high-disclosure platform environment \cite{Ref3,Ref63,Ref65}.
\subsection{Status Deflation as a Behavioral Account of Hostility Toward Achievement Displays}

The behavioral coding, rather than the density table, carries the main interpretive weight of this study.
Trolling in the corpus is assembled from a small set of moves: a target is selected from what a post makes visible, a motive is implied, and the attack is phrased through sarcasm, belittling, negation, or escalation.
Status deflation names the most consistent of these assemblies, in which an achievement that has been shared is publicly reframed as unearned, exaggerated, or undeserving of attention.

This interpretation is consistent with social comparison theory, which predicts that people evaluate their self-worth against salient reference points \cite{Ref42,Ref63}. On visual platforms, curated displays of achievement make upward comparisons frequent and vivid, while algorithmic distribution intensifies the visibility of status-signaling content \cite{Ref3,Ref53}. Under these conditions, trolling can be understood as a symbolic challenge to the legitimacy of status hierarchies, a mechanism we describe as status deflation \cite{Ref65}. Prior work has shown that situational factors, community norms, and platform design shape trolling behavior \cite{Ref39,Ref55,Ref60}. Our findings extend this account by showing that the target of the post matters as much as the interaction context: achievement-related sharing creates a recurring discursive arena in which users negotiate who deserves recognition, what counts as merit, and which achievements are legitimate. This reading also aligns with research on the attention economy, where user-generated participation is productive yet contentious digital labor \cite{Ref64}.

Three affordances of the platform shape how status deflation is performed. Achievement displays are visual and comparable, because a credential, an offer letter, or a follower count can be read at a glance and ranked against others. Engagement is public and countable, so a hostile comment reaches an audience and can be endorsed by others. Recommendation clusters similar content, which means that a commenter meets a steady supply of comparable achievements rather than an occasional one. None of these affordances causes hostility, but together they make the reduction of another person's achievement a legible and repeatable public move, which is why the behavior is patterned rather than idiosyncratic.

This interpretation does not require assuming that every commenter consciously intends to deflate another user's status. Many comments may be experienced by their authors as jokes, critical feedback, or deserved correction, and the line between legitimate criticism and trolling is often contested by participants themselves. What makes the pattern observable is not the psychological intention of any single individual but its consistency across the corpus: hostile responses recur when the post activates an achievement-related comparison, and they take similar rhetorical forms whether the target is an institution, a career, a lifestyle, or a personal trait. For design research, this suggests that interventions should not attempt to infer hidden malicious intent in every comment. Instead, they can focus on altering the conditions under which status comparisons become available for attack, such as reducing the amplification of competitive signals, providing alternative frames for achievement, and giving users tools to manage the visibility of vulnerable self-presentation \cite{Ref53,Ref55}.

\subsection{The Cultural Specificity of Trolling in the Chinese Context}

The observed trolling patterns are deeply embedded in the contemporary Chinese socio-cultural landscape, particularly the interplay between Involution and Lying Flat. Trolling in our dataset often targets symbols of elite achievement, such as Project 985/211 credentials, reflecting broader resentment toward perceived structural inequalities and the diminishing returns of traditional meritocracy \cite{Ref65,Ref66}. Recent cross-national evidence also shows that users in less democratic and less economically equal societies report higher levels of online hostility, which supports the structural interpretation of our findings \cite{Ref72}.

Unlike the more generalized antagonism found in Western contexts, Chinese social media trolling frequently serves as a form of Status Deflation, in which users deploy sarcasm and skepticism to challenge the authenticity of high-status signals, thereby alleviating their own status anxiety in an increasingly competitive social environment. This pattern differs from accounts of trolling in predominantly Western, anonymous forums, where disinhibition and dispositional traits such as the Dark Tetrad play a central explanatory role \cite{Ref10,Ref60}. On Xiaohongshu, hostility is frequently tied to identifiable achievement displays and culturally specific debates over meritocracy. The distinction matters for moderation: a system calibrated only to lexical toxicity or personality-based profiles will miss the collective, status-oriented logic that organizes much of the hostility in our data.

The cultural account offered here is not intended to treat Chinese social media as exceptional in kind. Similar dynamics of resentment, envy, and status negotiation can be found in many comparison-intensive online environments. What differs is the concrete semiotic repertoire through which these dynamics are expressed: the salience of Project 985 and 211 designations, the cultural references to Neijuan and Tangping, the importance of regional identity in personal narratives, and the platform conventions that make educational and career achievements especially legible. A moderation system that understands these local referents can interpret a comment such as ``a 211 is much stronger than a 985'' as an intervention in a status dispute rather than as ordinary information exchange. The TMS taxonomy is valuable precisely because it makes such culturally embedded references visible as topics and strategies rather than treating them as noise around otherwise universal forms of toxicity \cite{Ref52,Ref68}.

\subsection{Practical Implications for Platform Governance and Design}

Our findings have five practical implications. First, moderation should be aimed at contexts in which achievement is displayed and ranked, not at vocabulary that happens to be hostile. The corpus shows that hostility clusters where a post makes an accomplishment legible and comparable, so review capacity can be concentrated in those threads. Keyword filtering alone is insufficient, because much of the hostility is sarcastic, ironic, or lexically positive \cite{Ref68}. Context-aware classifiers that read target, motive, and rhetorical form together are more likely to flag status deflation without suppressing legitimate criticism \cite{Ref70}.

Second, moderation should read rhetorical form and not only surface hostility. Because the recurring strategies in the corpus are sarcasm, negation, and indirect questioning, a system tuned to profanity will systematically under-detect status deflation. Target and strategy signals can be combined at the point of triage, and the codebook can serve as the label schema that moderators and models share \cite{Ref68,Ref70,Schluger2022}.

Third, governance should remain human-centered. Prior work shows that classification choices shape how harassment is experienced and who is served by a platform's response, and that moderators and automated systems collaborate in ways that are rarely a simple substitution \cite{Ref69,Ref70,Chandrasekharan2019}. Our taxonomy can support this collaboration by making the basis of a classification inspectable, so that a moderator can see why a comment was flagged as targeting a particular topic, motive, or strategy. Community-based detection may also help identify abusive norms that recur across communities \cite{Ref71}. Automation then has to sit inside a governance process that remains accountable to users \cite{Ref35,Ref54}.

Fourth, design interventions should address the social comparison context that triggers trolling. Reducing the salience of competitive status signals, providing contextual cues that challenge upward comparisons, and offering empathy prompts in high-stakes discussion areas may mitigate the disinhibition that lowers the perceived cost of hostile interaction \cite{Ref55,Ref60}. Interventions should be evaluated for side effects, because design changes that reduce achievement signaling could also affect self-presentation practices that users value. Transparency about moderation rules and outcomes is important for maintaining trust, particularly in regulatory environments where content governance is highly visible \cite{Ref34}.

Fifth, high-risk strategies should trigger expedited safety pathways. Although S4 through S7 are less frequent in the coded sample, provocation, intimidation, identity-exposure hints, and sexual harassment create immediate risks that are not fully addressed by semantic triage alone \cite{Ref69}. When a comment is assigned one of these strategies, platforms can route it to rapid human review, support reporting and evidence preservation, and connect affected users with safety tools; community-based reporting can supplement these automated flags \cite{Ref69,Ref71}.

Across these implications, a common design principle emerges: moderation systems should preserve room for legitimate disagreement while raising the cost of status-based degradation. Context-aware thresholds can reduce the burden on users who share vulnerable experiences, and strategy-aware classifiers can route sarcastic attacks to human review when a comment targets an achievement claim. Norm-based and community-led responses remain a necessary complement, since field evidence shows that lightweight interventions can reduce harassment without centralized enforcement \cite{Matias2019}. The TMS framework can further support audit interfaces in which moderators see not only a predicted label but also the target, motive, and strategy evidence behind it. Such interfaces would make moderation decisions contestable and would give users a clearer account of why content was removed or kept, a condition for legitimacy in large platforms \cite{Ref69,Ref70}.

%% CSCW/PACM HCI convention: limitations read as a top-level section instead of a
%% Discussion subsection. Heading level only; prose untouched.
\section{Limitations and Future Work}\label{sec:limitations}

Several limitations bound the interpretation and generalizability of our findings, which also point toward fertile avenues for future research.

First, the sampling frame bounds every quantitative statement in this paper. Strata were selected for status-related content, so the corpus shows how hostility is organized inside achievement-oriented discourse and cannot estimate how often trolling occurs on the platform as a whole. The density contrasts in Table~\ref{tab:trolling_distribution} partly reflect this keyword choice: had we sampled non-status topics more heavily, the same comments would appear as a smaller share of a larger frame. We report these contrasts because they describe what the sampled contexts contained, and we base the behavioral claims on coding rather than on the contrasts. The study is also platform-specific and cross-sectional, because its visual culture may not transfer to Weibo, TikTok, or forum-based ecosystems with different affordances. We also cannot determine how trolling responds to policy shifts, algorithmic changes, or broader socioeconomic events. Future work could pair keyword-stratified sampling with random samples across multiple platforms and track TMS categories longitudinally, including causal designs that link moderation interventions to changes in prevalence and severity.

Second, the analytical scope is limited by what each dimension can support and by the text-only corpus. Only the target dimension was assigned at corpus scale, while motivations and strategies require reading stance and irony in context. We therefore treat the latter as qualitative findings supported by the dual-coded sample rather than as prevalence estimates. Two researchers independently coded 147 trolling instances and reached Cohen's kappa values of 0.816 (Topic), 0.804 (Strategy), and 0.842 (Motivation). Even with this agreement, the development of the TMS framework remains an interpretive process shaped by the researchers' socio-cultural perspectives. LLM-based classification adds label noise, particularly when distinguishing blunt criticism from subtle, sarcastic provocation. The textual analysis does not yet make full use of the visual and multimodal dimensions of Xiaohongshu. Comments frequently deploy emojis, image references, and platform-specific visual conventions to mark irony, and the attacked posts often carry photographs whose content is not represented in our text-only coding. Future work could extend the TMS framework to multimodal annotation, pairing comment text with the post image, caption, and surrounding thread. Such work could also involve platform moderators in participatory audits and use more diverse coding teams to test the robustness of the taxonomy.

\section{Conclusion}\label{sec13}

This study investigated trolling behavior on Chinese social media through a mixed-methods analysis of 60,823 comments, integrating LLM-assisted classification, qualitative TMS thematic coding, and quantitative distribution analysis of thematic targets.
Behaviorally, the corpus shows a consistent practice: commenters select a target that a post makes visible, impute a motive, and phrase the attack through a small set of rhetorical forms, with status deflation recurring across the sampled strata. The density contrasts we report describe those strata and are not estimates of platform-wide prevalence.
Qualitatively, the taxonomy shows how hostile engagement is organized around specific targets, motivations, and rhetorical strategies, with sarcastic status deflation and direct verbal aggression recurring in patterned rather than random ways.
Taken together, status deflation and status negotiation form the most prominent pathway in the sampled discourse, driven by conditions of competition and status anxiety, while identity-targeted harassment and emotional attacks coexist with that pattern and require different governance attention.
For platform governance, our results advocate context-aware, topic-sensitive moderation strategies that move beyond generic keyword filtering toward interventions calibrated to specific socio-cultural dynamics.

\bibliographystyle{ACM-Reference-Format}
\bibliography{custom}

\end{document}